\documentclass[conference]{IEEEtran}
\IEEEoverridecommandlockouts
\usepackage{cite}
\usepackage{graphicx}
\usepackage{xcolor}
\usepackage{comment}
\usepackage{booktabs}
\usepackage{tabularx}
\usepackage{algorithm}
\usepackage{algpseudocode}
\usepackage{amsmath}
\usepackage{amssymb}
\usepackage{array}
\usepackage{url}
\usepackage{pifont}
\usepackage{cleveref}

\newcommand{\indicator}{\mathbf{1}}

\begin{document}

\bstctlcite{IEEEexample:BSTcontrol}

\title{Learning When to Invoke OSD: Selective Postprocessing for qLDPC Decoding}


\author{
  \IEEEauthorblockN{Bryan Pan and Yufeng Xin}
  \IEEEauthorblockA{RENCI, University of North Carolina at Chapel Hill\\
    Chapel Hill, NC, USA\\
    panb, yxin@renci.org}
}

\maketitle

\begin{abstract}
Belief propagation with ordered-statistics decoding (BP+OSD) is a strong finite-length decoder for quantum low-density parity-check (qLDPC) codes. Higher-order OSD can improve decoding performance but also incur substantial computational cost, and its marginal benefit varies considerably across decoding trials. This tradeoff has not been studied quantitatively under a unified budgeted evaluation framework. In this paper, we formulate the budgeted OSD escalation problem: after running BP/OSD-0, which syndrome instances should be escalated to OSD-1 when only a prescribed fraction may receive the deeper post-processing? We propose a learning-based solution that trains a machine learning model to estimate the probability that escalation corrects an OSD-0 failure. An escalation score is then defined and combined with a tie-aware, validation-calibrated rule to satisfy the budget requirement. We generate a large labeled dataset across five qLDPC code instances and three Pauli-noise families. Evaluation results support the selective OSD method as a valid extension to the BP+OSD decoder. The trained machine learning models show superior error recovery performance and promising generalizability across noise levels and QEC codes. 
\end{abstract}

\section{Introduction} \label{sec:introduction}
\IEEEPARstart{Q}{uantum} low-density parity-check (qLDPC) codes are promising candidates for reducing the qubit overhead of fault-tolerant quantum computation~\cite{Bravyi2024BBMemory, PanteleevKalachev2022GoodQLDPC}. Hypergraph-product (HGP), bivariate-bicycle (BB), and other qLDPC constructions showed attractive combinations of block length, encoding rate, and distance~\cite{TillichZemor2014QLDPC, Bravyi2024BBMemory, PanteleevKalachev2022GoodQLDPC}. Realizing these benefits requires code structure optimization, efficient syndrome extraction circuits, layouts, and decoders to provide a practical advantage in lowering logical error rate~\cite{Swierkowska2026ECCentric, Bravyi2024BBMemory, yoder2025tourgrossmodularquantum, Tremblay2022ThinPlanar}. 

BP+OSD is a widely used decoding approach for qLDPC codes that combines iterative belief-propagation message passing with ordered-statistics postprocessing~\cite{Kschischang2001}. A conventional BP+OSD decoder applies the same OSD order to every shot~\cite{Panteleev_2021, Roffe_2020}. However, this static strategy ignores substantial shot-to-shot variation, where higher-order OSD may be unnecessary, redundant, or even detrimental. 

In this paper, we define a new budgeted postprocessing allocation decision problem on whether deeper OSD escalation is needed. We present a learning-based decoding solution that aims to avoid unnecessarily postprocessing rounds under a unified budgeted evaluation framework. For Quantum Error Correction (QEC) codes, short cycles, degeneracy, and correlations among stabilizer-equivalent error patterns can prevent the BP base decoder from converging to the correct logical class~\cite{PoulinChung2008}. OSD is commonly needed as a postprocessor~\cite{Panteleev_2021, Roffe_2020}. BP supplies a reliability ordering, and OSD uses global parity constraints to construct syndrome-consistent candidates. Increasing the OSD order expands the candidate search and can improve aggregate logical performance, at the cost of computational time~\cite{FossorierLin1995OSD}.

Our training dataset covers three HGP instances, two BB instances, three Pauli-noise families, and seven channel/rate domains per code. We evaluate pooled performance, held-out noise transfer, and held-out code-instance transfer. We compare several machine learning models across linear, tree, and neural architectures along with fairly selected single-feature heuristics. The primary performance results are presented with the selected histogram gradient-boosted tree model.

Overall, the study supports selective OSD as a valid extension to the BP+OSD decoder. Experimental results show that, at a requested $ 20\% $ budget, the learned policy recovers $ 92.93\% $ of the net logical improvement over always using OSD-1. At a requested $ 30\% $ budget, the recovery rate reaches $ 99.88\%. $ Held-out noise transfer remains strong after target-domain calibration, whereas code-instance transfer is heterogeneous. The learning-based model also demonstrates a substantial advantage over baseline heuristics in pooled, noise-transfer, and HGP-circulant settings.  
Our main contributions are:
\begin{itemize}
\item A budgeted OSD escalation decision problem definition. 
\item A paired OSD-0/1/2 trace dataset generated with $ 1260000 $ labeled shots and multiple independent simulation seeds, enabling shot-level rescue and regression analysis.
\item A set of machine learning models trained and evaluated on base classification and generalization performance with rescue-only learned policies under pooled, held-out-noise, and held-out-code protocols.
\end{itemize}

\section{Background and Related Work} \label{sec:background}

\subsection{Stabilizer and CSS qLDPC Codes} \label{subsec:background_css}
A stabilizer code is defined by commuting Pauli operators whose simultaneous $ +1 $ eigenspace forms the code space. A physical error produces syndromes determined by the stabilizers with which they anticommute, and a decoder uses syndromes to identify the error. We consider Calderbank-Shor-Steane (CSS) codes defined by a pair of binary parity-check matrices $ H_X$ and $ H_Z$ to address both bit-flip and phase-flip erros~\cite{CalderbankShor1996, Steane1996, Gottesman1997, PoulinChung2008}.
Quantum LDPC codes use sparse $ H_X $ and $ H_Z, $ enabling message-passing decoders with cost approximately proportional to the Tanner-graph size~\cite{Kschischang2001, PoulinChung2008, Roffe_2020,TillichZemor2014QLDPC}.

\subsubsection{HGP and Bivariate-Bicycle Constructions} \label{subsec:background_constructions}
Hypergraph-product (HGP) codes construct a CSS code from classical parity-check matrices
$$ H_1 \in \mathbb{F}_2^{m_1\times n_1}, \quad H_2 \in \mathbb{F}_2^{m_2\times n_2}. $$
The matrices $ H_X $ and $ H_Z $ are defined as
\begin{align*}
H_X &= \left[H_1 \otimes I_{n_2} \mid I_{m_1} \otimes H_2^T\right], \\
H_Z &= \left[I_{n_1}\otimes H_2 \mid H_1^T\otimes I_{m_2}\right],
\end{align*}
which automatically satisfies $ H_XH_Z^T = 0. $ HGP codes can combine constant encoding rate with distance scaling as the square root of block length, but their Tanner graphs and logical structures depend strongly on the classical seed matrices~\cite{TillichZemor2014QLDPC}. We therefore treat different HGP codes as distinct domains.

Bivariate-bicycle (BB) codes are structured CSS codes formed from sparse commuting matrices generated by bivariate cyclic shifts. They can be written as
$$ H_X = [A \mid B], \quad H_Z = [B^T \mid A^T], $$
where the commutation of $ A $ and $ B $ ensures the CSS constraint. Suitable sparse choices produce compact finite-rate codes with favorable finite-length performance~\cite{Bravyi2024BBMemory, yoder2025tourgrossmodularquantum}. For error components $ e_X, e_Z \in \mathbb{F}_2^n, $ the syndromes are
$$ \sigma_Z = H_Ze_X^T, \quad \sigma_X = H_Xe_Z^T. $$

Syndrome consistency does not guarantee logical success. If $ \hat{e} $ is the returned correction, the residual $ e + \hat{e} $ has zero syndrome but may be either a stabilizer or a nontrivial logical operator~\cite{Gottesman1997, Panteleev_2021}. We note this distinction is important because the postprocessing search iterations in the decoder may return syndrome-consistent corrections in different logical classes. 

\subsection{BP+OSD Decoding} \label{subsec:background_bp}
\begin{figure*}[t]
\centering
\includegraphics[width=\textwidth]{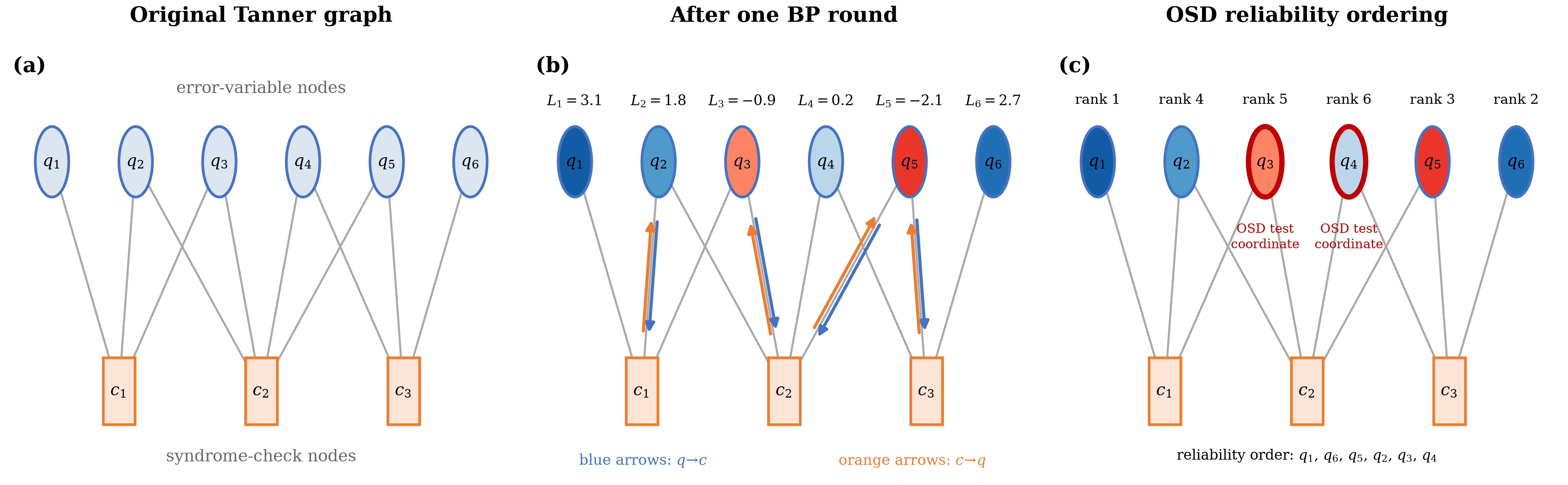}
\caption{Use of a Tanner graph by BP and OSD.
(a) The original Tanner graph.
(b) After one BP round, messages have been exchanged along the graph
edges and each variable has an updated log-likelihood ratio $ L_i. $
(c) OSD retains the same Tanner-graph constraints but orders the
variables using the BP reliability magnitudes $ |L_i|; $ the least
reliable coordinates, outlined in red, are used to construct additional
candidate corrections.}
\label{fig:tanner_bp_osd}
\end{figure*}

BP operates on a Tanner graph representation of the qLDPC code, where variable nodes represent error coordinates, check nodes represent syndrome constraints, and messages combine channel priors with neighboring-check information over the edges. After each round, BP produces a soft reliability, such as a log-likelihood ratio $ L_i $, for every error coordinate. The process is illustrated in Fig.~\ref{fig:tanner_bp_osd}(a-b). 

Its performance can nevertheless be limited by short cycles and quantum degeneracy. Standard BP estimates individual error patterns rather than directly aggregating probabilities over stabilizer-equivalent logical classes, which can lead to weak, symmetric, or oscillatory messages~\cite{PoulinChung2008, LiuPoulin2019NeuralBP}. The BP base decoder may converge to a valid correction, fail to satisfy the syndrome, reach its iteration limit, or return a syndrome-consistent correction in the wrong logical class~\cite{PoulinChung2008, Panteleev_2021, Roffe_2020}. These behaviors motivate postprocessing. 

Ordered-statistics decoding (OSD) complements BP reliabilities with the global parity constraints. It orders coordinates by $ |L_i|$, selects a linearly independent basis, and applies Gaussian elimination to construct a syndrome-consistent candidate. We keep the BP update rule fixed and use its posterior reliabilities to order coordinates for OSD, as shown in Fig.~\ref{fig:tanner_bp_osd}(c). OSD-0 forms a base candidate without nonzero test patterns. Higher orders additionally enumerate low-weight test patterns over unreliable coordinates. Higher orders can improve logical performance, but their candidate count and scoring cost grow rapidly~\cite{FossorierLin1995OSD, Panteleev_2021, Roffe_2020}. 

BP and OSD are therefore complementary: BP supplies inexpensive soft information, while OSD enforces global linear constraints. OSD-like postprocessing has produced substantial improvements for degenerate qLDPC codes, and BP+OSD has been evaluated across broad families of HGP codes~\cite{Panteleev_2021, Roffe_2020}.

\subsection{Other qLDPC Decoders} \label{subsec:background_other_decoders}
Small-set-flip provides provable guarantees for quantum expander codes~\cite{Leverrier2015QuantumExpander}, while BP+SSF hybrids combine message-passing information with combinatorial correction~\cite{Grospellier2021Combining}. Other approaches modify the decoding trajectory or replace OSD with less expensive postprocessing. Examples include stabilizer inactivation, BP-guided decimation, and ordered-Tanner-forest methods~\cite{duCrest2022StabilizerInactivation, Yao2024GuidedDecimation, deMartiiOlius2026OTF}.

Machine learning has also been used to modify BP updates, predict corrections or logical observables directly, and exploit correlations not represented by simple channel models~\cite{LiuPoulin2019NeuralBP, TorlaiMelko2017NeuralDecoder, Baireuther2018CorrelatedErrors}. Graph-neural approaches further aim to preserve qLDPC code structure and scalability~\cite{Ninkovic2024GNN}. In these approaches, the learned model typically acts within, modifies, or partially replaces the decoder.

Our approach differs from both of these directions. We neither design a new postprocessor nor replace BP+OSD with a learned decoder. Instead, we use BP+OSD as a controlled setting in which the same shot is evaluated at multiple OSD orders, and learning is used only to decide whether the additional computation should be invoked.\footnote{Throughout this paper, a shot denotes one independently sampled physical error, together with its resulting syndrome and decoder outcome under a fixed code and noise setting.} This paired evaluation reveals substantial shot-level variation: Higher-order OSD may rescue a lower-order OSD failure, leave the logical outcome unchanged, or reverse an earlier success with a wrong correction. Consequently, the meaningful objective should be a decision policy: whether invoking higher-order OSD improves the logical outcome for the same shot. Based on this insight, we hypothesize that this decision can be predicted from an inexpensive BP/OSD-0 trace through a learned model.

\section{Methodology} \label{sec:methodology}

Let $ D_k $ denote the BP+OSD decoder with OSD order $ k \in \{0, \dots, w\}. $ Higher OSD orders generally require more candidate evaluations and therefore incur greater computational cost. We study a budgeted escalation problem: after obtaining the OSD-$ k $ result for a shot, should the decoder retain that result or invoke OSD-$ (k + 1)? $ Because our experiments indicate that OSD-2 provides negligible additional improvement over OSD-1 on the evaluated dataset, we set $ w = 2 $ and focus primarily on the OSD-0 to OSD-1 escalation.

The requested invocation budget is defined as $ q \in [0, 1] $, defined as the target fraction of shots for which the higher-order OSD postprocessor may be invoked. In the primary OSD-0 to OSD-1 setting, $ q $ is therefore the target OSD-1 invocation fraction after OSD-0 has already been run.

Our proposed decoder solution consists of three steps: the base BP/OSD-0 path is run first and produces a compact trace;  a learned model assigns each shot a rescue score; a validation-calibrated policy then invokes OSD-1 only on a prescribed fraction of shots. 

To train this model, we construct a dataset. Each data sample represents a shot experiment: a sampled physical error is decoded with OSD-0, OSD-1, $ \dots, $ and OSD-$ w $ under aligned simulation seeds and shot indices. The resulting records contain the BP/OSD-0 trace features, the logical outcome at each OSD order, and shot-level rescue and regression indicators. The feature set contains the physical error rate, syndrome and correction weights, residual syndrome weights, convergence indicators, iteration counts, and measured base-path durations produced by BP+OSD-0 trace as summarized in Table~\ref{tab:trace_features}. The primary positive label is an OSD-1 rescue decision. The learned model is evaluated using the realized logical failure rate, the fraction of the OSD-1 gain recovered, adherence to the requested invocation budget, and transfer capability to held-out domains.

\begin{table}[htbp]
\centering
\caption{BP/OSD-0 trace features used by the selective policy.}
\label{tab:trace_features}
\setlength{\tabcolsep}{0pt} 
\begin{tabular*}{\columnwidth}{@{\extracolsep{\fill}} lp{0.35\textwidth}} 
\toprule
Feature group & Features \\
\midrule
Noise parameter & $ p $ \\
Syndrome weights & \texttt{sx\_weight}, \texttt{sz\_weight} \\
Correction weights & \texttt{base\_x\_correction\_weight}, \texttt{base\_z\_correction\_weight} \\
Residual syndrome & \texttt{base\_x\_residual\_syndrome\_weight}, \texttt{base\_z\_residual\_syndrome\_weight} \\
BP convergence & \texttt{base\_x\_converged}, \texttt{base\_z\_converged} \\
BP iterations & \texttt{base\_x\_iterations}, \texttt{base\_z\_iterations} \\
Decode syndrome & \texttt{base\_x\_decode\_syndrome\_weight}, \texttt{base\_z\_decode\_syndrome\_weight} \\
Base-path duration & \texttt{base\_x\_decode\_seconds}, \texttt{base\_z\_decode\_seconds}, \texttt{base\_decode\_seconds} \\
\bottomrule
\end{tabular*}
\end{table}

\subsection{OSD Rescue Decision and Selective Policy} \label{subsec:decoding_budgets}
Let $ D_0, D_1, $ and $ D_2 $ denote BP+OSD decoders with OSD orders 0, 1, and 2. For shot $ i, $ define
$$ f_i^{(k)} = \indicator\left\{D_k \text{ produces a logical failure} \right\}, \quad k\in\{0,1,2\}. $$
Thus, $ f_i^{(k)} = 1 $ denotes logical failure and $ f_i^{(k)} = 0 $ denotes logical success. The rescue indicator of escalation is
$$ y_i^{(1)} = \indicator\left\{f_i^{(0)} = 1 \wedge f_i^{(1)} = 0\right\}. $$
The realized shot-level improvement is
$$ \Delta_i^{(1)} = f_i^{(0)} - f_i^{(1)}. $$
Thus, $ \Delta_i^{(1)} = 1 $ for a rescue, $ \Delta_i^{(1)} = -1 $ for a regression, and $ \Delta_i^{(1)} = 0 $ when the logical outcome is unchanged.

We cast the escalation decision as a rare-event binary classification problem. The model produces the rescue score
$$ r_i = g_\theta(x_i) \approx \mathbb{P}\left(y_i^{(1)} = 1 \mid x_i\right), $$
where $ \theta $ denotes the trained model parameters and $ x_i $ denotes the feature vector of shot $ i. $ A larger $ r_i $ indicates a higher estimated probability of successful rescue. The rescue scores are ranked to prioritize cases within the available budget.

Given a binary escalation action $ a_i \in \{0, 1\}, $ where $ a_i = 1 $ means that shot $ i $ is escalated to OSD-1 and $ a_i = 0 $ means that the OSD-0 result is retained, the logical-failure indicator under the selective escalation policy is
$$ f_i^{(\pi)} = a_i f_i^{(1)} + (1 - a_i)f_i^{(0)}. $$
Here, the selective escalation policy $ \pi $ is the complete decision rule that maps the OSD-0 trace, rescue score, and calibrated boundary to the escalation action $ a_i. $ Its shot-level improvement relative to always using OSD-0 is $ a_i\Delta_i^{(1)}. $ Therefore, escalating a rescue shot improves the logical outcome, escalating a regression shot worsens the logical outcome, and not escalating a shot preserves its OSD-0 outcome. Algorithm~\ref{alg:selective_osd} summarizes the inference procedure for the escalation policy.
\begin{algorithm}[ht]
\caption{OSD escalation inference}
\label{alg:selective_osd}
\begin{algorithmic}[1]
\Require Syndrome $ \sigma_i, $ base decoder $ D_0, $ OSD-1 decoder $ D_1, $ score model $ g_\theta, $ calibrated boundary $ (\gamma, \rho), $ stable shot key $ k_i, $ tie seed $ s $
\State Run BP/OSD-0 decoder $ D_0 $ on $ \sigma_i $
\State Extract trace features $ x_i $
\State Compute rescue score $ r_i = g_\theta(x_i) $
\State Compute deterministic tie value $ u_i = H(k_i, s) \in [0, 1) $
\If{$ r_i > \gamma $ or ($ r_i = \gamma $ and $ u_i < \rho $)}
    \State Run OSD-1 decoder $ D_1 $ and return its correction
\Else
    \State Return the OSD-0 correction
\EndIf
\end{algorithmic}
\end{algorithm}

\subsection{Tie-Aware Calibration of the Escalation Boundary}
\label{subsec:validation_calibration}

Calibration converts the continuous rescue scores into binary escalation actions while targeting the requested invocation budget. Separate from both the training data and the test data, a validation dataset $ \mathcal{V} $ is generated to determine the escalation boundary and does not update the trained model parameters. The targeted number of escalated validation shots is
$$ m = \operatorname{round}\left(q|\mathcal{V}|\right). $$
Let $ \gamma $ be the $ m^{th}$ largest rescue score on $ \mathcal{V}. $ A boundary tie occurs when multiple validation shots have the same score $ \gamma. $ Let $ n_{>} $ denote the number of validation scores strictly greater than $ \gamma, $ and let $ n_{=} $ denote the number equal to $ \gamma. $ Because every shot with a score greater than $ \gamma $ is escalated, the required fraction of the tied boundary group is
$$ \rho = \frac{m - n_{>}}{n_{=}}. $$

For each shot, a reproducible pseudo-uniform tie-breaking value is computed via a hash function
$$ u_i = H(k_i,s) \in [0, 1), $$
where $ k_i $ is a stable shot identifier and $ s $ is a fixed hash seed. The escalation action is
$$ a_i(\gamma, \rho) = \indicator\{r_i > \gamma\} + \indicator\{r_i = \gamma\}\indicator\{u_i < \rho\}. $$
This rule escalates every shot whose score is above the calibrated boundary and only a fraction $ \rho $ of the shots tied at the boundary. The hash-based tie breaker makes the action reproducible and avoids requiring access to the scores of other shots. Under uniform hashing, the expected number selected from the boundary tie group on the validation set is $ m - n_{>}. $ Thus, the calibration rule targets $ m $ escalations on $ \mathcal{V}, $ up to the random variation of the deterministic hash values within the tied group.

The realized OSD-1 invocation fraction on a test set $ \mathcal{T} $ is
$$ \widehat{q}_{\text{test}} = \frac{1}{|\mathcal{T}|}\sum_{i\in\mathcal{T}} a_i. $$
The realized fraction may differ from the requested fraction $ q $ because the test-score distribution and the size of the boundary tie group may differ from those of the validation set. Two calibration protocols are evaluated:
\begin{itemize}
\item \textbf{Target-validation calibration:}
The score model is trained without target-domain training samples, but $(\gamma, \rho)$ is calibrated using a held-out validation set drawn from the target domain. These target-domain validation data are used only to determine the escalation boundary. 

\item \textbf{Source-validation calibration:}
Both the score model and the escalation boundary $(\gamma, \rho)$ are fitted using source-domain data and transferred unchanged to the held-out target domain. No target-domain training or validation data are used. This stricter protocol evaluates whether both the score ranking and the calibrated decision boundary transfer shift in the score distribution.
\end{itemize}

\subsection{Evaluation Metrics}
\label{subsec:evaluation_metrics}
For a test set $ \mathcal{T} $ of $ n $ shots, the logical failure rates obtained by always using OSD-0, always using OSD-1, and using the policy $ \pi $ are
$$
p_{\text{fail}}^{(0)} = \frac{1}{n}\sum_i f_i^{(0)}, \;
p_{\text{fail}}^{(1)} = \frac{1}{n}\sum_i f_i^{(1)}, \;
p_{\text{fail}}^{(\pi)} = \frac{1}{n}\sum_i f_i^{\pi)}.
$$
The principal metric is the fraction of the net OSD-1 gain:
$$ G_{\text{OSD1}} = \frac{p_{\text{fail}}^{(0)} - p_{\text{fail}}^{(\pi)}}{p_{\text{fail}}^{(0)} - p_{\text{fail}}^{(1)}}. $$
A value of zero means no net improvement over OSD-0, one means that the policy matches the net improvement of always using OSD-1, and above one means the policy captures rescues while avoiding regressions incurred by always OSD-1.

Ranking quality is summarized by ROC-AUC and average precision. At a specified budget, conditional rescue precision and rescue recall are
$$
P_{\text{cond}} = \frac{\sum_i a_i y_i^{(1)}}{\sum_i a_i}, \quad
R_{\text{rescue}} = \frac{\sum_i a_i y_i^{(1)}}{\sum_i y_i^{(1)}}.
$$

\subsection{Heuristic and Machine Learning Models} \label{subsec:models}
Baseline heuristics can be constructed using random selection or a single feature. For machine models, we evaluated logistic regression, shallow and deeper histogram GBDT (histogram gradient-boosted classifier)~\cite{Friedman2001GradientBoosting}, random forests~\cite{Breiman2001RandomForests}, Extra Trees~\cite{Geurts2006ExtraTrees}, a small multilayer perceptron, weighted-binary-cross-entropy and focal-loss MLPs~\cite{Lin2017FocalLoss}, residual MLPs, a polynomial-feature residual MLP, and a gated focal-loss MLP. Five independent model seeds are evaluated. 

These models use the same rescue label and calibration procedure. For each protocol and requested budget, these heuristics and models are compared on identical test records after using grouped cross-validation on the target validation set, with simulation seed as the grouping variable. Based on this procedure, we select a histogram-based gradient-boosted decision tree (GBDT) as the primary model. The selected GBDT uses $ 200 $ boosting iterations, a learning rate of $ 0.06, $ and an $ \ell_2 $-regularization parameter of $ 0.01. $

The dataset is generated using mutually independent simulation seeds to produce mean values and confidence intervals. The analysis also computes exact Clopper-Pearson intervals for rare-event precision and recall and paired hierarchical bootstrap intervals for fixed-policy comparisons, stratified by code, channel, and physical error rate. 

\section{Experiments} 
\label{sec:experiment}
\subsection{Dataset} \label{subsec:setup_codes}
The experiment for dataset generation spans five qLDPC code instances, three Pauli-noise families, multiple physical error rates, three data splits, three OSD orders, and five simulation seeds. The aligned traces are merged into one supervised dataset containing base-path features, logical outcomes, and rescue/regression labels. Table~\ref{tab:code_families} lists the evaluated qLDPC code instances that contain three HGP codes and two BB codes~\cite{TillichZemor2014QLDPC, Bravyi2024BBMemory}. The HGP instances differ in their underlying classical construction and are treated as distinct transfer domains.

\begin{table}[t]
\centering
\small
\caption{Code instances used in the selective-OSD dataset.}
\label{tab:code_families}
\begin{tabular}{llrr}
\toprule
Code identifier & Construction & $ n $ & $ k $ \\
\midrule
\texttt{hgp\_circulant\_320} & HGP & 320 & 64 \\
\texttt{hgp\_random\_regular\_320} & HGP & 320 & 64 \\
\texttt{hgp\_repetition\_265} & HGP & 265 & 1 \\
\texttt{bb\_l10\_m10} & BB & 200 & 2 \\
\texttt{bb\_l12\_m12} & BB & 288 & 2 \\
\bottomrule
\end{tabular}
\end{table}

Each code is evaluated under depolarizing noise, biased-X noise with bias ratio $ 10{:}1{:}1, $ and biased-Z noise with bias ratio $ 1{:}1{:}10. $ Depolarizing noise uses $ p \in \{0.02, 0.04, 0.06\}, $ while each biased channel uses $ p \in \{0.04, 0.06\}. $ A domain is defined by a code instance, a noise family, and a physical error rate. Thus, each code has seven channel/rate domains. Data in each code/channel/rate domain are split across independent simulation seeds as follows:
\begin{itemize}
\item training set: four seeds with $ 5000 $ shots each
\item validation set: three seeds with $ 2000 $ shots each
\item test set: five seeds with $ 2000 $ shots each
\end{itemize}
The final dataset contains $ 700000 $ training, $ 210000 $ validation, and $ 350000 $ test shots, for a total of $ 1260000 $ labeled samples.

We refer to the Cartesian product of code instance, channel/rate domain, data split, simulation seed, and OSD order as the trace-generation grid. Each cell of this grid produces one trace shard containing decoder outputs for a fixed experimental configuration. The seed-specific trace-generation grid contains
 $5 \times 7 \times (4 + 3 + 5) \times 3 = 1260$ 
trace shards. The factors correspond, respectively, to five code instances, seven channel/rate domains per code, twelve simulation seeds across the training, validation, and test splits, and three OSD orders. Matching the OSD-0, OSD-1, and OSD-2 shards generated with the same code, channel/rate domain, split, and simulation seed yields
 $5 \times 7 \times (4 + 3 + 5) = 420 $
aligned OSD-order groups used to construct the paired counterfactual outcomes.

\begin{table}[t]
\centering
\small
\caption{Summary of the dataset.}
\label{tab:dataset_summary}
\begin{tabular}{lr}
\toprule
Quantity & Value \\
\midrule
Code instances & 5 \\
Noise families & 3 \\
Channel/rate domains per code & 7 \\
OSD orders & 3 \\
Trace shards & 1,260 \\
Aligned OSD-order groups & 420 \\
Labeled shots & 1,260,000 \\
Features per shot & 16 \\
OSD-1 rescues over OSD-0 & 12,759 \\
OSD-1 regressions from OSD-0 & 1,810 \\
OSD-2 rescues over OSD-1 & 41 \\
\bottomrule
\end{tabular}
\end{table}

\subsection{Evaluation Protocols} \label{subsec:evaluation_protocols}
\subsubsection{Pooled evaluation}
The pooled protocol combines records from all evaluated code instances, noise families, and physical error rates. The model is trained on the union of all domain-specific training sets, calibrated on the union of all validation sets, and evaluated on the union of all test sets. Thus, every domain is represented in each data split, although the individual shots and simulation seeds are disjoint.

\subsubsection{Held-out noise evaluation}
For each held-out-noise experiment, all training records from one noise family are excluded. The model is trained on the remaining noise families and evaluated on the omitted family. Under target-validation calibration, validation records from the omitted noise family are used only to determine $ (\gamma, \rho). $ Under source-validation calibration, no target-domain records are used for either model fitting or boundary calibration.

\subsubsection{Held-out code-instance evaluation}
For each held-out-code experiment, all training records from one code instance are excluded. The model is trained on the remaining code instances and evaluated on the omitted instance. Other codes from the same construction family may remain in training. Consequently, this protocol measures cross-instance transfer rather than leave-one-construction-family-out generalization.

Table~\ref{tab:protocol_sizes} lists the main protocol sizes and the number of rescue positives in each test set obtained using the selected histogram GBDT model. Held-out models are trained on all source-domain training records. Threshold calibration uses the held-out target validation set in the primary protocol.

\begin{table}[htbp]
\centering
\caption{Main evaluation protocols.}
\label{tab:protocol_sizes}
\setlength{\tabcolsep}{0pt} 
\begin{tabular*}{\columnwidth}{@{\extracolsep{\fill}} lrrrr} 
\toprule
Protocol & Train rows & Validation rows & Test rows & Test rescues \\
\midrule
Pooled all domains & 700000 & 210000 & 350000 & 3503 \\
Held-out HGP circulant & 560000 & 42000 & 70000 & 820 \\
Held-out HGP rand-regular & 560000 & 42000 & 70000 & 1194 \\
Held-out HGP repetition & 560000 & 42000 & 70000 & 17 \\
Held-out BB $ 10 \times 10 $ & 560000 & 42000 & 70000 & 934 \\
Held-out BB $ 12 \times 12 $ & 560000 & 42000 & 70000 & 538 \\
Held-out depolarizing & 400000 & 90000 & 150000 & 1004 \\
Held-out biased-X & 500000 & 60000 & 100000 & 1280 \\
Held-out biased-Z & 500000 & 60000 & 100000 & 1219 \\
\bottomrule
\end{tabular*}
\end{table}

The pooled, HGP, and held-out-noise protocols are evaluated primarily at requested OSD-1 fractions of $ 20\% $ and $ 30\%. $ The pooled curve also includes $ 5\% $ and $ 10\%. $ The BB protocols use $ 5\% $ and $ 10\% $ because their rescue events are concentrated in a much smaller fraction of shots. Every result reports both requested and actual test allocation.


Data generation and model training were executed on a 16-node cluster with one head node and 15 workers created on the NSF Fabric testbed~\cite{fabric-2019}. Workers generated code/noise trace domains and independent model/protocol jobs; the head node rebuilt and audited the manifest, formed paired labels, aggregated repeated model seeds, and produced evaluation results. 

\section{Results} \label{sec:results}

Unless otherwise stated, learned-policy results are means over five model-training seeds; intervals reported below summarize variation across those seeds. The principal evaluation metric is the fraction of the net logical-failure-rate improvement using the selector over always running through OSD-1. Our main findings are as follows. First, OSD-1 rescues are rare, but they are strongly concentrated by the learned score in pooled, held-out-noise, and BB evaluations. Second, tie-aware target: domain calibration closely enforces the requested invocation budget, including on the BB instances for which the previous threshold rule saturated. Third, at a requested $ 20\% $ pooled budget, the policy upgrades $ 19.69\% $ of shots and recovers $ 92.93\% $ of the net OSD-1 gain. At a requested $ 30\% $ budget, it upgrades $ 29.75\% $ and recovers $ 99.88\%. $ Finally, model transfer performance across held-out code instances remains heterogeneous. The learned model is effective on the HGP circulant code, weak on the HGP random-regular code, and outperformed by simple heuristics on the two BB codes. 

\subsection{Benefits of OSD-1 and OSD-2} \label{subsec:results_osd_budget}
Because OSD-0, OSD-1, and OSD-2 are evaluated on matched physical-error samples, changes in logical outcome can be counted shot by shot. Across the full $ 1260000 $-shot dataset, OSD-1 rescues $ 12759 $ OSD-0 failures and regresses on $ 1810 $ OSD-0 successes. OSD-2 provides only $ 41 $ additional rescues over OSD-1, a negligible margin to warrant an escalation. The meaningful allocation problem on the evaluated grid is therefore the OSD-0 to OSD-1 decision. 

Table~\ref{tab:osd1_rescues_regressions} reports OSD-0 to OSD-1 outcomes on each test protocol. In the pooled test set, OSD-1 produces $ 3503 $ rescues and $ 461 $ regressions, for a net reduction of $ 3042 $ logical failures. The balance between rescues and regressions varies substantially by code. OSD-1 is nearly shotwise monotone on held-out HGP random-regular, where only seven regressions occur among $ 70000 $ test shots. By contrast, the two BB instances contain $ 242 $ and $ 173 $ regressions, respectively, so their net improvements are substantially smaller than their rescue counts. This distinction motivates evaluating the rescue predictor through the realized policy failure rate rather than rescue recall alone.

\begin{table*}[t]
\centering
\small
\caption{Shot-level changes from OSD-0 to OSD-1 on the test protocols.}
\label{tab:osd1_rescues_regressions}
\resizebox{\textwidth}{!}{%
\begin{tabular}{lrrrrrr}
\toprule
Setting & Test shots & OSD-0 failures & OSD-1 failures & Rescues & Regressions & Net improvement \\
\midrule
Pooled all domains & 350000 & 99483 & 96441 & 3503 & 461 & 3042 \\
\midrule
Held-out HGP circulant & 70000 & 34082 & 33298 & 820 & 36 & 784 \\
Held-out HGP random-regular & 70000 & 62268 & 61081 & 1194 & 7 & 1187 \\
Held-out HGP repetition & 70000 & 133 & 119 & 17 & 3 & 14 \\
Held-out BB $ 10 \times 10 $ & 70000 & 1856 & 1164 & 934 & 242 & 692 \\
Held-out BB $ 12 \times 12 $ & 70000 & 1144 & 779 & 538 & 173 & 365 \\
\midrule
Held-out depolarizing & 150000 & 37194 & 36262 & 1004 & 72 & 932 \\
Held-out biased-X & 100000 & 31103 & 30025 & 1280 & 202 & 1078 \\
Held-out biased-Z & 100000 & 31186 & 30154 & 1219 & 187 & 1032 \\
\bottomrule
\end{tabular}}
\end{table*}

\subsection{Predictability of OSD-1 Rescue Events} \label{subsec:results_prediction}
Table~\ref{tab:prediction_metrics} reports average ranking performance for the rescue-only GBDT. Average precision should be interpreted relative to the low rescue-positive rate in each test protocol.

\begin{table*}[t]
\centering
\small
\caption{OSD-1 rescue ranking and selected-set enrichment of the rescue-only GBDT.}
\label{tab:prediction_metrics}
\resizebox{\textwidth}{!}{%
\begin{tabular}{lrrrrrr}
\toprule
Setting & Positive rate & ROC-AUC & Average precision & Budget & Conditional precision & Rescue recall \\
\midrule
Pooled all domains & $ 1.001\% $ & 0.955 & 0.270 & $ 20\% $ & $ 4.76\% $ & $ 93.68\% $ \\
\midrule
Held-out HGP circulant & $ 1.171\% $ & 0.803 & 0.045 & $ 20\% $ & $ 3.23\% $ & $ 53.00\% $ \\
Held-out HGP random-regular & $ 1.706\% $ & 0.589 & 0.031 & $ 20\% $ & $ 2.08\% $ & $ 23.79\% $ \\
Held-out HGP repetition & $ 0.024\% $ & 0.696 & 0.001 & $ 20\% $ & $ 0.05\% $ & $ 36.47\% $ \\
Held-out BB $ 10 \times 10 $ & $ 1.334\% $ & 0.982 & 0.293 & $ 5\% $ & $ 25.11\% $ & $ 92.89\% $ \\
Held-out BB $ 12 \times 12 $ & $ 0.769\% $ & 0.973 & 0.121 & $ 5\% $ & $ 13.82\% $ & $ 87.73\% $ \\
\midrule
Held-out depolarizing & $ 0.669\% $ & 0.926 & 0.090 & $ 20\% $ & $ 3.18\% $ & $ 93.53\% $ \\
Held-out biased-X & $ 1.280\% $ & 0.922 & 0.191 & $ 20\% $ & $ 5.49\% $ & $ 84.44\% $ \\
Held-out biased-Z & $ 1.219\% $ & 0.921 & 0.162 & $ 20\% $ & $ 5.21\% $ & $ 83.81\% $ \\
\bottomrule
\end{tabular}}
\end{table*}

The pooled model achieves a mean ROC-AUC of $ 0.955 $ with a model-seed interval of $ [0.954, 0.956]. $ At the requested $ 20\% $ budget, its selected set has a $ 4.76\% $ rescue rate, compared with a pooled base rate of $ 1.00\%, $ and contains $ 93.68\% $ of all rescuable shots. Held-out noise transfer shows the same trend: the selected-set rescue rates are $ 3.18\%, 5.49\%, $ and $ 5.21\% $ for depolarizing, biased-X, and biased-Z noise, respectively.

Cross-code transfer is less uniform. Held-out HGP circulant retains positive ranking, with ROC-AUC $ 0.803 $ and $ 53.00\% $ rescue recall at the $ 20\% $ operating point. Held-out HGP random-regular is substantially harder: ROC-AUC is $ 0.589, $ and the policy captures only $ 23.79\% $ of rescues while upgrading $ 19.50\% $ of shots. The result is better than chance but provides only weak concentration. The HGP repetition percentages should be interpreted as diagnostic because the test protocol contains only $ 17 $ rescues.

The strongest concentration occurs on the two BB instances. At a requested $ 5\% $ budget, the selected-set rescue rate is $ 25.11\% $ for BB $ 10 \times 10 $ and $ 13.82\% $ for BB $ 12 \times 12, $ compared with base rescue rates of $ 1.33\% $ and $ 0.77\%. $ These results show that BB outcome-changing shots are highly identifiable.

\subsection{Validation-Calibrated Selective OSD} \label{subsec:results_selective_osd}
We next evaluate the complete selective policy using tie-aware thresholds calibrated on target-domain validation data. Table~\ref{tab:main_selective_results} reports the principal operating points with mean gain  $G_{\text{OSD1}}$ with its $ 95\% $ confidence interval.  

\begin{table*}[t]
\centering
\scriptsize
\caption{Target-validation selective OSD performance for the rescue-only GBDT. Gain is the fraction of the net logical improvement of always running OSD-1 that is recovered by the selective policy.}
\label{tab:main_selective_results}
\resizebox{\textwidth}{!}{%
\begin{tabular}{lrrrrr}
\toprule
Setting & Requested & Actual & Policy LFR & OSD-1 gain [model-seed interval] & Rescue recall \\
\midrule
Pooled all domains & $ 5\% $ & $ 4.81\% $ & 0.278539 & $ 65.56\% \ [64.60, 66.51] $ & $ 69.02\% $ \\
Pooled all domains & $ 10\% $ & $ 9.64\% $ & 0.277373 & $ 78.98\% \ [78.37, 79.59] $ & $ 81.16\% $ \\
Pooled all domains & $ 20\% $ & $ 19.69\% $ & 0.276160 & $ 92.93\% \ [92.63, 93.24] $ & $ 93.68\% $ \\
Pooled all domains & $ 30\% $ & $ 29.75\% $ & 0.275556 & $ 99.88\% \ [99.81, 99.95] $ & $ 99.87\% $ \\
\midrule
Held-out HGP circulant & $ 20\% $ & $ 19.25\% $ & 0.480877 & $ 53.65\% \ [51.25, 56.05] $ & $ 53.00\% $ \\
Held-out HGP circulant & $ 30\% $ & $ 29.40\% $ & 0.478971 & $ 70.66\% \ [69.41, 71.92] $ & $ 70.32\% $ \\
Held-out HGP random-regular & $ 20\% $ & $ 19.50\% $ & 0.885554 & $ 23.52\% \ [22.07, 24.97] $ & $ 23.79\% $ \\
Held-out HGP random-regular & $ 30\% $ & $ 29.18\% $ & 0.883563 & $ 35.27\% \ [32.75, 37.78] $ & $ 35.48\% $ \\
Held-out HGP repetition & $ 20\% $ & $ 19.68\% $ & 0.001817 & $ 41.43\% \ [37.46, 45.39] $ & $ 36.47\% $ \\
Held-out HGP repetition & $ 30\% $ & $ 29.83\% $ & 0.001791 & $ 54.29\% \ [21.94, 86.63] $ & $ 50.59\% $ \\
\midrule
Held-out BB $ 10 \times 10 $ & $ 5\% $ & $ 4.94\% $ & 0.016960 & $ 96.65\% \ [93.19, 100.10] $ & $ 92.89\% $ \\
Held-out BB $ 10 \times 10 $ & $ 10\% $ & $ 9.86\% $ & 0.016629 & $ 100.00\% \ [100.00, 100.00]$ & $ 100.00\% $ \\
Held-out BB $ 12 \times 12 $ & $ 5\% $ & $ 4.88\% $ & 0.011689 & $ 89.26\% \ [85.90, 92.62] $ & $ 87.73\% $ \\
Held-out BB $ 12 \times 12 $ & $ 10\% $ & $ 9.63\% $ & 0.011129 & $ 100.00\% \ [100.00, 100.00] $ & $ 100.00\% $ \\
\midrule
Held-out depolarizing & $ 20\% $ & $ 19.69\% $ & 0.242132 & $ 93.80\% \ [92.54, 95.05] $ & $ 93.53\% $ \\
Held-out depolarizing & $ 30\% $ & $ 30.02\% $ & 0.241747 & $ 100.00\% \ [100.00, 100.00] $ & $ 100.00\% $ \\
Held-out biased-X & $ 20\% $ & $ 19.67\% $ & 0.302132 & $ 82.54\% \ [81.01, 84.08] $ & $ 84.44\% $ \\
Held-out biased-X & $ 30\% $ & $ 29.67\% $ & 0.300512 & $ 97.57\% \ [96.99, 98.15] $ & $ 97.63\% $ \\
Held-out biased-Z & $ 20\% $ & $ 19.60\% $ & 0.303374 & $ 82.23\% \ [79.01, 85.45] $ & $ 83.81\% $ \\
Held-out biased-Z & $ 30\% $ & $ 29.85\% $ & 0.301876 & $ 96.74\% \ [96.00, 97.49] $ & $ 96.78\% $ \\
\bottomrule
\end{tabular}}
\end{table*}

The pooled result trend shows that most of the available gain is concentrated in a small set of shots. A $ 4.81\% $ actual escalation rate recovers $ 65.56\% $ of the net OSD-1 gain, and a $ 9.64\% $ rate recovers $ 78.98\%. $ At the targeted $ 20\% $ budget, the policy recovers $ 92.93\% $ of the gain, while the $ 30\% $ budget is statistically indistinguishable from always using OSD-1.

Model transfer performance across noise families remains strong with target-domain threshold calibration. At the $ 20\% $ operating point, the selector recovers $ 93.80\% $ of OSD-1 gain on held-out depolarizing noise and approximately $ 82\% $ on each biased-noise family. Increasing the requested budget to $ 30\% $ raises these values to $ 100.00\%, 97.57\%, $ and $ 96.74\%, $ respectively.

Model Transfer performance across codes is mixed. HGP circulant retains a positive rescue gain, recovering $ 53.65\% $ of OSD-1 gain at $ 20\% $ and $ 70.66\% $ at $ 30\%. $ HGP random-regular remains the weakest gain, with only $ 23.52\% $ and $ 35.27\% $ gain recovered respectively. For the BB codes, a $ 5\% $ budget recovers $ 96.65\% $ and $ 89.26\% $ of the available gain. At a requested $ 10\% $ budget, the actual upgrade fractions are $ 9.86\% $ and $ 9.63\%, $ and both BB policies recover the full net gain of always running OSD-1.

\subsection{Target and Source Calibration} \label{subsec:results_transfer}
Table~\ref{tab:calibration_shift} compares target-domain validation calibration with source-domain threshold transfer at the main budget point. Target calibration keeps the actual allocation close to the requested budget in every protocol. Source calibration can instead substantially over- or under-allocate OSD-1 because the score distribution shifts between source and target domains.

\begin{table*}[t]
\centering
\small
\caption{Calibration shift for the rescue-only GBDT. Target calibration uses validation data from the deployment domain while source calibration transfers a threshold selected on the training domains.}
\label{tab:calibration_shift}
\resizebox{\textwidth}{!}{%
\begin{tabular}{lrrrrr}
\toprule
Setting & Requested & Target actual & Target gain & Source actual & Source gain \\
\midrule
Held-out HGP circulant & $ 20\% $ & $ 19.25\% $ & $ 53.65\% $ & $ 51.51\% $ & $ 99.72\% $ \\
Held-out HGP random-regular & $ 20\% $ & $ 19.50\% $ & $ 23.52\% $ & $ 80.33\% $ & $ 100.00\% $ \\
Held-out HGP repetition & $ 20\% $ & $ 19.68\% $ & $ 41.43\% $ & $ 7.72\% $ & $ 41.43\% $ \\
Held-out BB $ 10 \times 10 $ & $ 5\% $ & $ 4.94\% $ & $ 96.65\% $ & $ 0.34\% $ & $ 6.82\% $ \\
Held-out BB $ 12 \times 12 $ & $ 5\% $ & $ 4.88\% $ & $ 89.26\% $ & $ 0.27\% $ & $ 4.77\% $ \\
Held-out depolarizing & $ 20\% $ & $ 19.69\% $ & $ 93.80\% $ & $ 17.91\% $ & $ 89.42\% $ \\
Held-out biased-X & $ 20\% $ & $ 19.67\% $ & $ 82.54\% $ & $ 31.52\% $ & $ 99.13\% $ \\
Held-out biased-Z & $ 20\% $ & $ 19.60\% $ & $ 82.23\% $ & $ 31.21\% $ & $ 97.95\% $ \\
\bottomrule
\end{tabular}}
\end{table*}

The HGP source thresholds over-select strongly, upgrading $ 51.51\% $ of HGP circulant shots and $ 80.33\% $ of HGP random-regular shots for a nominal $ 20\% $ budget. Their high recovered gain is therefore obtained by spending far more than the requested allocation. The BB shift has the opposite sign: source calibration upgrades less than $ 0.4\% $ of either BB test set and recovers less than $ 7\% $ of the available gain. The biased-noise protocols are also over-selected by roughly eleven to twelve percentage points. These results separate two calibration issues. Boundary ties are controlled by the tie-aware rule, whereas cross-domain score-scale shift remains and motivates target-domain calibration when strict budget adherence is required.

\subsection{Comparison with baseline heuristics} \label{subsec:results_heuristics}
We compare the learned rescue model with single-feature heuristics chosen without access to the test set. For each protocol and budget, the heuristic is selected by simulation-seed-grouped cross-validation on the validation data and is then evaluated once on the held-out test set. Table~\ref{tab:heuristic_baselines} reports the learned policy and the selected heuristic at the same requested budget.

\begin{table*}[t]
\centering
\scriptsize
\caption{Comparison with fairly validation-selected heuristics. The final column is learned gain minus heuristic gain in percentage points.}
\label{tab:heuristic_baselines}
\resizebox{\textwidth}{!}{%
\begin{tabular}{lrrlrrr}
\toprule
Setting & Learned actual & Learned gain & Selected heuristic & Heuristic actual & Heuristic gain & Difference \\
\midrule
Pooled all domains & $ 19.69\% $ & $ 92.93\% $ & BP-only decode time & $ 20.09\% $ & $ 74.65\% $ & $ +18.28 $ \\
Held-out HGP circulant & $ 19.25\% $ & $ 53.65\% $ & OSD-0 decode time & $ 21.23\% $ & $ 42.47\% $ & $ +11.17 $ \\
Held-out HGP random-regular & $ 19.50\% $ & $ 23.52\% $ & Random selection & $ 20.19\% $ & $ 22.16\% $ & $ +1.36 $ \\
Held-out HGP repetition & $ 19.68\% $ & $ 41.43\% $ & BP-only decode time & $ 22.47\% $ & $ 71.43\% $ & $ -30.00 $ \\
Held-out BB $ 10 \times 10 $ & $ 4.94\% $ & $ 96.65\% $ & BP-only decode time & $ 4.91\% $ & $ 100.87\% $ & $ -4.22 $ \\
Held-out BB $ 12 \times 12 $ & $ 4.88\% $ & $ 89.26\% $ & Correction weight & $ 4.89\% $ & $ 100.00\% $ & $ -10.74 $ \\
Held-out depolarizing & $ 19.69\% $ & $ 93.80\% $ & OSD-0 decode time & $ 19.88\% $ & $ 80.90\% $ & $ +12.90 $ \\
Held-out biased-X & $ 19.67\% $ & $ 82.54\% $ & BP-only decode time & $ 19.37\% $ & $ 70.50\% $ & $ +12.04 $ \\
Held-out biased-Z & $ 19.60\% $ & $ 82.23\% $ & OSD-0 decode time & $ 20.55\% $ & $ 75.97\% $ & $ +6.26 $ \\
\bottomrule
\end{tabular}}
\end{table*}

The ML model shows a clear advantage in pooled evaluation, where it improves recovered gain by $ 18.28 \%$ over the validation-selected decode-time heuristic. It also provides substantial improvements on held-out depolarizing, biased-X, biased-Z, and HGP circulant. On HGP random-regular, the learned policy is only $ 1.36 \%$ better than random selection, consistent with the weak ROC-AUC in Table~\ref{tab:prediction_metrics}.

The BB results support a different conclusion. BP-only decode time recovers slightly more than the net gain of always running OSD-1 on BB $ 10 \times 10, $ and correction weight recovers the full net gain on BB $ 12 \times 12. $ Values above $ 100\% $ are possible because a selective policy can capture rescues while avoiding some regressions incurred by always running OSD-1. The learned policy remains effective, but the best BB-specific single-feature rules are better. 

\subsection{Comparison of different ML models} \label{subsec:results_models}
We next compare the primary rescue-only histogram GBDT with alternative linear, tree-ensemble, and neural architectures. All models are trained with the same dataset, target-domain validation calibration, and tie-aware budget rule. The comparison summaries contain the pooled protocol and seven held-out protocols; HGP repetition is absent from these auxiliary runs. Across the alternatives, actual allocations remain close to the requested budgets: $ 19.28\% - 20.13\% $ for nominal $ 20\% $ budget and $ 4.83\% - 5.04\% $ for nominal $ 5\%  $ BB budget.

Table~\ref{tab:model_family_comparison} reports mean recovered OSD-1 gain with these models. In the pooled protocol, the deeper neural models cluster between $ 94.44\% $ and $ 95.00\% $ recovered gain, compared with $ 92.93\% $ for the primary GBDT. The residual focal-loss MLP gives the strongest pooled point estimate at $ 95.00\%. $ Neural models also improve the held-out-noise point estimates: the best entries are $ 97.96\% $ for depolarizing noise, $ 88.50\% $ for biased-X, and $ 87.98\% $ for biased-Z. These gains over the primary GBDT are modest relative to the large advantage over single-feature heuristics reported in Section~\ref{subsec:results_heuristics}.

\begin{table*}[t]
\centering
\scriptsize
\caption{Recovered OSD-1 gain, in percent, for alternative rescue-prediction architectures at the main target-calibrated operating point. Pooled, HGP, and noise-transfer columns use a requested $ 20\% $ budget, while BB columns use $ 5\%. $}
\label{tab:model_family_comparison}
\resizebox{\textwidth}{!}{%
\begin{tabular}{lrrrrrrrr}
\toprule
Model & Pooled & HGP-C & HGP-RR & BB-10 & BB-12 & Depol. & Bias-X & Bias-Z \\
\midrule
Primary GBDT & $ 92.93 $ & $ 53.65 $ & $ 23.52 $ & $ 96.65 $ & $ 89.26 $ & $ 93.80 $ & $ 82.54 $ & $ 82.23 $ \\
\midrule
Logistic regression & $ 83.53 $ & $ 53.32 $ & $ 10.87 $ & $ 100.29 $ & $ 100.00 $ & $ 79.29 $ & $ 76.35 $ & $ 82.27 $ \\
Shallow histogram GBDT & $ 93.23 $ & $ 53.83 $ & $ 26.54 $ & $ 99.71 $ & $ 91.23 $ & $ 94.21 $ & $ 82.00 $ & $ 86.92 $ \\
Deep histogram GBDT & $ 93.85 $ & $ 50.64 $ & $ 26.87 $ & $ 93.50 $ & $ 86.03 $ & $ 92.60 $ & $ 83.40 $ & $ 83.91 $ \\
Random forest & $ 93.46 $ & $ 48.21 $ & $ 19.38 $ & $ 96.53 $ & $ 86.58 $ & $ 94.10 $ & $ 83.21 $ & $ 78.78 $ \\
Extra Trees & $ 91.26 $ & $ 47.07 $ & $ 19.46 $ & $ 98.41 $ & $ 100.00 $ & $ 96.14 $ & $ 80.80 $ & $ 77.91 $ \\
Small MLP & $ 91.91 $ & $ 62.24 $ & $ 24.26 $ & $ 99.42 $ & $ 100.27 $ & $ 88.95 $ & $ 83.58 $ & $ 84.88 $ \\
\midrule
Deep MLP, weighted BCE & $ 94.48 $ & $ 58.16 $ & $ 24.18 $ & $ 99.13 $ & $ 100.00 $ & $ 97.96 $ & $ 85.81 $ & $ 87.21 $ \\
Deep MLP, focal loss & $ 94.58 $ & $ 55.99 $ & $ 27.13 $ & $ 99.71 $ & $ 100.00 $ & $ 97.64 $ & $ 84.14 $ & $ 84.98 $ \\
Residual MLP, focal loss & $ 95.00 $ & $ 60.71 $ & $ 27.63 $ & $ 99.86 $ & $ 100.00 $ & $ 97.21 $ & $ 88.50 $ & $ 87.98 $ \\
Polynomial residual MLP, focal loss & $ 94.44 $ & $ 60.33 $ & $ 31.34 $ & $ 99.71 $ & $ 100.27 $ & $ 96.35 $ & $ 86.36 $ & $ 86.24 $ \\
Gated MLP, focal loss & $ 94.51 $ & $ 60.97 $ & $ 24.68 $ & $ 98.99 $ & $ 100.27 $ & $ 96.78 $ & $ 88.13 $ & $ 87.98 $ \\
\bottomrule
\end{tabular}}
\end{table*}

Model choice matters more under code-instance shift. On HGP circulant, the small MLP recovers $ 62.24\% $ of OSD-1 gain, and the best deeper neural result is $60.97\%$, compared with $ 53.65\% $ for the primary GBDT. On HGP random-regular, the polynomial residual MLP raises recovered gain from $ 23.52\% $ to $ 31.34\%. $ This is a meaningful improvement, but the absolute result remains weak and does not remove the transfer limitation. The BB protocols are comparatively insensitive to model family: logistic regression recovers $ 100.29\% $ on BB $ 10 \times 10, $ while several tree and neural models recover approximately the full net OSD-1 gain on BB $ 12 \times 12. $ This reinforces the conclusion that BB outcome-changing shots are separated by a comparatively simple trace structure. Overall, more expressive neural models can improve several point estimates, particularly for held-out noise and HGP transfer, but no architecture makes performance uniform across codes.

\section{Conclusion} \label{sec:conclusion}
This work formulates a budgeted OSD escalation decision problem to achieve a better tradeoff between decoding performance and computational overhead, a key challenge in QEC. Rather than always applying OSD-1, a rescue predictor ranks shots using features extracted from the BP/OSD-0 step and makes escalation decisions under a requested budget. 

Through simulation, we generate a dataset that contains $ 1260000 $ shots, which in total contains $ 12759 $ OSD-1 rescues and only $ 41 $ additional OSD-2 rescues. So we conclude that the meaningful escalation decision on the evaluated grid is OSD-0 to OSD-1. Based on this dataset, we design a learning-based solution to answer this decision problem. We conduct extensive evaluation over several baseline heuristics and machine learning models, and specifically evaluate the model transfer capability across different QEC codes and noise conditions. 

The present evidence supports selective OSD depth as a valid part of the BP+OSD decoder. The trained machine learning model provides a clear advantage over baseline heuristics in pooled, held-out-noise, and HGP-circulant settings. In pooled evaluation, the primary rescue GBDT upgrades $ 19.69\% $ of shots at a requested $ 20\% $ budget and recovers $ 92.93\% $ of the net OSD-1 improvement. At a requested $ 30\% $ budget, it recovers $ 99.88\%. $ Transfer across held-out Pauli-noise families is strong after target-domain calibration.   

Our results show mixed cross-code transfer performance. The histogram GBDT model offers little advantage on HGP random-regular and is outperformed by the shot feature based heuristics on both BB codes. Other machine learning models show improved cross-code transfer performance for HGP code, but not uniformly. More advanced model study is needed to improve the generalizability.

Tie-aware calibration resolves an important practical problem in training a model with validation. However, source-threshold transfer remains unreliable in several held-out domains, showing that tie handling and cross-domain score shift are distinct issues. It is interesting to study target-based calibration. 

Future work is needed to identify and isolate features affected by the experimental settings, such as the time durations. Model studies with broader code families and block lengths, circuit-level and repeated-syndrome noise, and integrated implementations are also needed. A more accurate measurement benchmark of the true incremental cost of OSD escalation on different compute platforms is also needed.

\bibliographystyle{IEEEtran}
\bibliography{refs}

@IEEEtranBSTCTL{IEEEexample:BSTcontrol,
  CTLuse_forced_etal       = "yes",
  CTLmax_names_forced_etal = "6",
  CTLnames_show_etal       = "1"
}

@article{Roffe_2020,
   title={Decoding across the quantum low-density parity-check code landscape},
   volume={2},
   ISSN={2643-1564},
   url={http://dx.doi.org/10.1103/PhysRevResearch.2.043423},
   DOI={10.1103/physrevresearch.2.043423},
   number={4},
   journal={Physical Review Research},
   publisher={American Physical Society (APS)},
   author={Roffe, Joschka and White, David R. and Burton, Simon and Campbell, Earl},
   year={2020},
   month=Dec }

@article{Panteleev_2021,
   title={Degenerate Quantum LDPC Codes With Good Finite Length Performance},
   volume={5},
   ISSN={2521-327X},
   url={http://dx.doi.org/10.22331/q-2021-11-22-585},
   DOI={10.22331/q-2021-11-22-585},
   journal={Quantum},
   publisher={Verein zur Forderung des Open Access Publizierens in den Quantenwissenschaften},
   author={Panteleev, Pavel and Kalachev, Gleb},
   year={2021},
   month=Nov, pages={585} }

@article{Bravyi2024BBMemory,
   title={High-threshold and low-overhead fault-tolerant quantum memory},
   volume={627},
   ISSN={1476-4687},
   url={http://dx.doi.org/10.1038/s41586-024-07107-7},
   DOI={10.1038/s41586-024-07107-7},
   number={8005},
   journal={Nature},
   publisher={Springer Science and Business Media LLC},
   author={Bravyi, Sergey and Cross, Andrew W. and Gambetta, Jay M. and Maslov, Dmitri and Rall, Patrick and Yoder, Theodore J.},
   year={2024},
   month=Mar, pages={778–782} }

@article{yoder2025tourgrossmodularquantum,
      title={Tour de gross: A modular quantum computer based on bivariate bicycle codes}, 
      author={Theodore J. Yoder and Eddie Schoute and Patrick Rall and Emily Pritchett and Jay M. Gambetta and Andrew W. Cross and Malcolm Carroll and Michael E. Beverland},
      year={2025},
      eprint={2506.03094},
      archivePrefix={arXiv},
      primaryClass={quant-ph},
      url={https://arxiv.org/abs/2506.03094}, 
}

@article{TillichZemor2014QLDPC,
author = {Tillich, Jean-Pierre and Zemor, Gilles},
title = {Quantum LDPC Codes With Positive Rate and Minimum Distance Proportional to the Square Root of the Blocklength},
year = {2014},
issue_date = {February 2014},
publisher = {IEEE Press},
volume = {60},
number = {2},
issn = {0018-9448},
url = {https://doi.org/10.1109/TIT.2013.2292061},
doi = {10.1109/TIT.2013.2292061},
journal = {IEEE Trans. Inf. Theor.},
month = feb,
pages = {1193–1202},
numpages = {10}
}

@article{Swierkowska2026ECCentric,
author = {\'{S}wierkowska, Aleksandra and Pflieger, Jannik and Giortamis, Emmanouil and Bhatotia, Pramod},
title = {ECCentric: An Empirical Analysis of Quantum Error Correction Codes},
year = {2026},
issue_date = {June 2026},
publisher = {Association for Computing Machinery},
address = {New York, NY, USA},
volume = {10},
number = {2},
url = {https://doi.org/10.1145/3805635},
doi = {10.1145/3805635},
journal = {Proc. ACM Meas. Anal. Comput. Syst.},
month = may,
articleno = {37},
numpages = {33}
}

@misc{PanteleevKalachev2022GoodQLDPC,
      title={Asymptotically Good Quantum and Locally Testable Classical LDPC Codes}, 
      author={Pavel Panteleev and Gleb Kalachev},
      year={2022},
      eprint={2111.03654},
      archivePrefix={arXiv},
      primaryClass={cs.IT},
      url={https://arxiv.org/abs/2111.03654}, 
}

@article{Tremblay2022ThinPlanar,
   title={Constant-Overhead Quantum Error Correction with Thin Planar Connectivity},
   volume={129},
   ISSN={1079-7114},
   url={http://dx.doi.org/10.1103/PhysRevLett.129.050504},
   DOI={10.1103/physrevlett.129.050504},
   number={5},
   journal={Physical Review Letters},
   publisher={American Physical Society (APS)},
   author={Tremblay, Maxime A. and Delfosse, Nicolas and Beverland, Michael E.},
   year={2022},
   month=July }

@article{PoulinChung2008,
      title={On the iterative decoding of sparse quantum codes}, 
      author={David Poulin and Yeojin Chung},
      year={2008},
      eprint={0801.1241},
      archivePrefix={arXiv},
      primaryClass={quant-ph},
      url={https://arxiv.org/abs/0801.1241}, 
}

@article{FossorierLin1995OSD,
  author={Fossorier, M.P.C. and Shu Lin},
  journal={IEEE Transactions on Information Theory}, 
  title={Soft-decision decoding of linear block codes based on ordered statistics}, 
  year={1995},
  volume={41},
  number={5},
  pages={1379-1396},
  doi={10.1109/18.412683}}

@misc{Gottesman1997,
      title={Stabilizer Codes and Quantum Error Correction}, 
      author={Daniel Gottesman},
      year={1997},
      eprint={quant-ph/9705052},
      archivePrefix={arXiv},
      primaryClass={quant-ph},
      url={https://arxiv.org/abs/quant-ph/9705052}, 
}

@article{CalderbankShor1996,
   title={Good quantum error-correcting codes exist},
   volume={54},
   ISSN={1094-1622},
   url={http://dx.doi.org/10.1103/PhysRevA.54.1098},
   DOI={10.1103/physreva.54.1098},
   number={2},
   journal={Physical Review A},
   publisher={American Physical Society (APS)},
   author={Calderbank, A. R. and Shor, Peter W.},
   year={1996},
   month=Aug, pages={1098–1105} }

@article{Steane1996,
   title={Simple quantum error-correcting codes},
   volume={54},
   ISSN={1094-1622},
   url={http://dx.doi.org/10.1103/PhysRevA.54.4741},
   DOI={10.1103/physreva.54.4741},
   number={6},
   journal={Physical Review A},
   publisher={American Physical Society (APS)},
   author={Steane, A. M.},
   year={1996},
   month=Dec, pages={4741–4751} }

@article{Kschischang2001,
  author={Kschischang, F.R. and Frey, B.J. and Loeliger, H.-A.},
  journal={IEEE Transactions on Information Theory}, 
  title={Factor graphs and the sum-product algorithm}, 
  year={2001},
  volume={47},
  number={2},
  pages={498-519},
  doi={10.1109/18.910572}}

@inproceedings{Leverrier2015QuantumExpander,
   title={Quantum Expander Codes},
   url={http://dx.doi.org/10.1109/FOCS.2015.55},
   DOI={10.1109/focs.2015.55},
   booktitle={2015 IEEE 56th Annual Symposium on Foundations of Computer Science},
   publisher={IEEE},
   author={Leverrier, Anthony and Tillich, Jean-Pierre and Zemor, Gilles},
   year={2015},
   month=Oct, pages={810–824} }

@article{Grospellier2021Combining,
   title={Combining hard and soft decoders for hypergraph product codes},
   volume={5},
   ISSN={2521-327X},
   url={http://dx.doi.org/10.22331/q-2021-04-15-432},
   DOI={10.22331/q-2021-04-15-432},
   journal={Quantum},
   publisher={Verein zur Forderung des Open Access Publizierens in den Quantenwissenschaften},
   author={Grospellier, Antoine and Grouès, Lucien and Krishna, Anirudh and Leverrier, Anthony},
   year={2021},
   month=Apr, pages={432} }

@misc{duCrest2022StabilizerInactivation,
      title={Stabilizer Inactivation for Message-Passing Decoding of Quantum LDPC Codes}, 
      author={Julien du Crest and Mehdi Mhalla and Valentin Savin},
      year={2023},
      eprint={2205.06125},
      archivePrefix={arXiv},
      primaryClass={quant-ph},
      url={https://arxiv.org/abs/2205.06125}, 
}

@misc{Yao2024GuidedDecimation,
      title={Belief Propagation Decoding of Quantum LDPC Codes with Guided Decimation}, 
      author={Hanwen Yao and Waleed Abu Laban and Christian Häger and Alexandre Graell i Amat and Henry D. Pfister},
      year={2024},
      eprint={2312.10950},
      archivePrefix={arXiv},
      primaryClass={cs.IT},
      url={https://arxiv.org/abs/2312.10950}, 
}

@article{deMartiiOlius2026OTF,
   title={An almost-linear time decoding algorithm for quantum LDPC codes under circuit-level noise},
   ISSN={2056-6387},
   url={http://dx.doi.org/10.1038/s41534-026-01292-1},
   DOI={10.1038/s41534-026-01292-1},
   journal={npj Quantum Information},
   publisher={Springer Science and Business Media LLC},
   author={deMarti iOlius, Antonio and Etxezarreta Martinez, Imanol and Roffe, Joschka and Etxezarreta Martinez, Josu},
   year={2026},
   month=June }

@article{LiuPoulin2019NeuralBP,
   title={Neural Belief-Propagation Decoders for Quantum Error-Correcting Codes},
   volume={122},
   ISSN={1079-7114},
   url={http://dx.doi.org/10.1103/PhysRevLett.122.200501},
   DOI={10.1103/physrevlett.122.200501},
   number={20},
   journal={Physical Review Letters},
   publisher={American Physical Society (APS)},
   author={Liu, Ye-Hua and Poulin, David},
   year={2019},
   month=May }

@article{TorlaiMelko2017NeuralDecoder,
   title={Neural Decoder for Topological Codes},
   volume={119},
   ISSN={1079-7114},
   url={http://dx.doi.org/10.1103/PhysRevLett.119.030501},
   DOI={10.1103/physrevlett.119.030501},
   number={3},
   journal={Physical Review Letters},
   publisher={American Physical Society (APS)},
   author={Torlai, Giacomo and Melko, Roger G.},
   year={2017},
   month=July }

@article{Baireuther2018CorrelatedErrors,
   title={Machine-learning-assisted correction of correlated qubit errors in a topological code},
   volume={2},
   ISSN={2521-327X},
   url={http://dx.doi.org/10.22331/q-2018-01-29-48},
   DOI={10.22331/q-2018-01-29-48},
   journal={Quantum},
   publisher={Verein zur Forderung des Open Access Publizierens in den Quantenwissenschaften},
   author={Baireuther, Paul and O’Brien, Thomas E. and Tarasinski, Brian and Beenakker, Carlo W. J.},
   year={2018},
   month=Jan, pages={48} }

@misc{Ninkovic2024GNN,
      title={Decoding Quantum LDPC Codes Using Graph Neural Networks}, 
      author={Vukan Ninkovic and Ognjen Kundacina and Dejan Vukobratovic and Christian Häger and Alexandre Graell i Amat},
      year={2024},
      eprint={2408.05170},
      archivePrefix={arXiv},
      primaryClass={quant-ph},
      url={https://arxiv.org/abs/2408.05170}, 
}

@article{Friedman2001GradientBoosting,
 ISSN = {00905364, 21688966},
 URL = {http://www.jstor.org/stable/2699986},
 author = {Jerome H. Friedman},
 journal = {The Annals of Statistics},
 number = {5},
 pages = {1189--1232},
 publisher = {Institute of Mathematical Statistics},
 title = {Greedy Function Approximation: A Gradient Boosting Machine},
 urldate = {2026-07-29},
 volume = {29},
 year = {2001}
}

@article{Breiman2001RandomForests,
  author  = {Breiman, Leo},
  title   = {Random Forests},
  journal = {Machine Learning},
  year    = {2001},
  volume  = {45},
  number  = {1},
  pages   = {5--32},
  doi     = {10.1023/A:1010933404324},
  url     = {https://doi.org/10.1023/A:1010933404324},
  issn    = {1573-0565}
}

@article{Geurts2006ExtraTrees,
  author  = {Geurts, Pierre and Ernst, Damien and Wehenkel, Louis},
  title   = {Extremely Randomized Trees},
  journal = {Machine Learning},
  year    = {2006},
  volume  = {63},
  number  = {1},
  pages   = {3--42},
  doi     = {10.1007/s10994-006-6226-1},
  url     = {https://doi.org/10.1007/s10994-006-6226-1},
  issn    = {1573-0565}
}

@misc{Lin2017FocalLoss,
      title={Focal Loss for Dense Object Detection}, 
      author={Tsung-Yi Lin and Priya Goyal and Ross Girshick and Kaiming He and Piotr Dollár},
      year={2018},
      eprint={1708.02002},
      archivePrefix={arXiv},
      primaryClass={cs.CV},
      url={https://arxiv.org/abs/1708.02002}, 
}

@article{fabric-2019,
  title={{FABRIC: A national-scale programmable experimental network infrastructure}},
  author={Baldin, Ilya and Nikolich, Anita and Griffioen, James and Monga, Indermohan Inder S and Wang, Kuang-Ching and Lehman, Tom and Ruth, Paul},
  journal={IEEE Internet Computing},
  volume={23},
  number={6},
  pages={38--47},
  publisher={IEEE}
}

\end{document}